\let\KernelLabel\label
\documentclass[aps,prd,reprint,groupedaddress,floatfix,showkeys]{revtex4-2}

\usepackage[T1]{fontenc}
\usepackage{amsmath}
\usepackage{amssymb}
\usepackage{slashed}
\usepackage{graphicx}
\AddToHook{package/nameref/before}{\let\label\KernelLabel}
\usepackage{hyperref}
\newcommand{\GeV}{\ensuremath{\,\mathrm{GeV}}}

\newcommand{\Mt}{\ensuremath{m_\tau}}
\newcommand{\fib}{\ensuremath{f_{\rm IB}}}
\newcommand{\egstar}{\ensuremath{E^{*}_{\gamma}}}
\newcommand{\egstarmax}{\ensuremath{E^{*}_{\gamma,\max}}}

\newcommand{\dd}{\mathrm{d}}
\newcommand{\PHOTOS}{\textsc{Photos}}
\newcommand{\TAUOLA}{\textsc{Tauola}}

\begin{document}

\title{Scalar QED corrections for
       \texorpdfstring{$\tau^-\!\to P^-\nu_\tau\gamma$ $(P=\pi,K)$}{τ⁻ → P⁻ ντ γ (P = π, K)}
       in PHOTOS Monte Carlo}

\author{N.K.~Baghel}%
 \email{Contact author: naveen.baghel@louisville.edu}
\author{Sw.~Banerjee}%
    \email{Contact author: swagato.banerjee@louisville.edu}
\affiliation{%
  University of Louisville, Louisville 40292, USA.
}%
\author{Z.~Was}%
 \email{Contact author: zbigniew.was@ifj.edu.pl}
\affiliation{%
Institute of Nuclear Physics Polish Academy of Sciences, PL-31342 Krakow, Poland.
}%

\begin{abstract}
QED bremsstrahlung in the decays $\tau^\pm\!\to P^\pm\nu_\tau$ with
a charged pseudoscalar meson $P=\pi,K$ is simulated with the \PHOTOS\ Monte Carlo,
interfaced with the \texttt{KK2F} and \TAUOLA\ Monte Carlo programs.
\PHOTOS\ matches the full matrix element in the soft-photon and collinear limits when universal kernels are used.
We extend the set of decay-channel-dependent emission kernels implemented in \PHOTOS\ by adding another one based on scalar QED,
which is expected to be more suitable in the high-energy regime.
We cross-check the installation in \PHOTOS\ against an implementation of the full QED matrix element
for inner-bremsstrahlung processes in the \TAUOLA\ Monte Carlo.
The size of the systematic uncertainty on the corrections is estimated using the average emitted photon multiplicity.

\end{abstract}


\maketitle

\section{Introduction}
\label{sec:intro}

Radiative corrections form a well-defined class of calculable effects
that must be kept under control before theoretical predictions
can be confronted with experimental data. Interest in these corrections
has grown among experimental collaborations, notably Belle~II, BESIII, the LHC experiments, and the future FCC
experiments, as radiative effects demand increasingly precise simulation.
For decays of particles and resonances, the Monte Carlo generator \PHOTOS~\cite{Barberio:1990ms,Barberio:1993qi},
which simulates the effects of radiative corrections, remains a popular choice.
It adds bremsstrahlung photons on top of the Born-level hard process
generated by host programs, for example, \TAUOLA~\cite{Jadach:1990mz, Jadach:1993hs}.
For single-photon radiation, the algorithm constructs an exact parametrization of the $(n+1)$-body phase space
by recovering coordinates from the lower-dimensional $n$-body phase-space manifold.
Three variables for the photon need to be added.
In the case of dilepton pair emission~\cite{Davidson:2010ew}, six extra variables are generated to completely parametrize
the resulting $(n+2)$-body phase space.
While the core algorithm has not changed over the years, its precision and range
of applicability have improved considerably~\cite{Golonka:2005pn}.
The exact scalar-QED kernel for $B$-mesons decaying into a pair of scalar mesons~\cite{Nanava:2006vv}
and the complete first-order matrix element for $Z$ decays~\cite{Golonka:2006tw} are already implemented
as one of the decay-channel-specific kernels, activated by input parameter switches.

In this paper, we extend the matrix element corrections to radiative decays of the $\tau$ lepton
into a single pseudoscalar meson and a neutrino. Specifically, we consider radiation in $\tau^-\!\to P^-\nu_\tau$ decays
to final states containing a pseudoscalar meson $P=\pi,K$. These decays are used in tests of lepton universality
and in the determination of $\alpha_{s}$ and $|V_{us}|$.
Such decays are not covered by the process-dependent matrix-element kernels
previously installed for other channels~\cite{Nanava:2006vv,Golonka:2006tw},
because the spin-1/2 nature of the parent must be taken into account here.
For universal process-independent kernels, \PHOTOS\ selects its kernel according
to the spins of the radiating parent and the charged daughters.
This is, however, an approximation, as is scalar QED.

The accompanying radiation in $\tau^-\!\to P^-\nu_\tau$ decays is the real-emission part of the $\mathcal{O}(\alpha)$
correction, and the required matrix element has long been known in closed
form~\cite{Decker:1993ut,Decker:1994ea,Decker:1994kw,Arroyo-Urena:2021nil};
it gives the inner-bremsstrahlung double-differential rate for arbitrary meson mass.
The calculation treats the meson as a point-like charged scalar and is exact to all orders in $r^2=m_P^2/\Mt^2$
only within that approximation.

Our task is to express the exact kernel of the scalar QED model
in terms of the generation variables of \PHOTOS~\cite{Golonka:2006tw,Nanava:2006vv},
keep it cleanly separated from the phase-space Jacobian and the presampler,
and verify that nothing else in the algorithm is disturbed.
The paper is organized as follows. Section~\ref{sec:kernel} collects the exact kernel
and the kernels currently used in \PHOTOS\ for $\tau^-\!\to P^-\nu_\tau$ decays.
Section~\ref{sec:impl} describes the implementation; Section~\ref{sec:tests} presents the tests and results,
including the photon multiplicity for the pion and kaon modes; and Section~\ref{sec:summary} summarizes the work.

\section{Full Matrix Element and the \PHOTOS\ implementation}
\label{sec:kernel}

\subsection{Inner bremsstrahlung for a spin-\texorpdfstring{\boldmath$\tfrac12$}{1/2} parent}
\label{sec:fib}

For the decay $\tau^-(s)\to P^-(p)\,\nu_\tau(q)\,\gamma(k)$,
the inner-bremsstrahlung amplitude~\cite{Decker:1993ut,Arroyo-Urena:2021nil} is:
\begin{equation}
  \mathcal M_{\rm IB}
  = \mathcal N\,\bar u_\nu(q)\,(1+\gamma_5)\!
    \left[\frac{p\cdot\varepsilon}{p\cdot k}
        + \frac{\slashed{k}\,\slashed{\varepsilon}}{2\,s\cdot k}
        - \frac{s\cdot\varepsilon}{s\cdot k}\right] u_\tau(s),
\label{eq:MIB}
\end{equation}
where $\mathcal N = e\,G_F V_P f_P \Mt$, $f_P$ is the meson decay constant, and $V_P$ is the relevant CKM element.
The first and third terms are the eikonal current of the charged daughter and the charged parent,
multiplying the Born-level matrix element; the middle term exists because the parent has spin $\frac{1}{2}$.
For a scalar parent, the amplitude consists of the eikonal currents and a constant vertex term~\cite{Nanava:2006vv}.

We use the dimensionless invariants as in
Ref.~\cite{Decker:1993ut}:
\begin{equation}
  x=\frac{2\,s\!\cdot\!k}{\Mt^2},\qquad
  y=\frac{2\,s\!\cdot\!p}{\Mt^2},\qquad
  r^2=\frac{m_P^2}{\Mt^2},
\label{eq:xy}
\end{equation}
so that in the $\tau$ rest frame, $x = \frac{2E^\star_\gamma}{m_\tau}$ 
and $y = \frac{2E^\star_P}{m_\tau}$ are the photon $(E^\star_\gamma)$ 
and meson $(E^\star_P)$ energies in units of $\Mt/2$. The phase-space boundaries are:
\begin{equation}
  0\le x\le 1-r^2,\qquad
  1-x+\frac{r^2}{1-x}\;\le\;y\;\le\;1+r^2 .
\label{eq:bounds}
\end{equation}

The meson dependence enters through $r^2$ so that the pion and the kaon
are both described by the same expressions~\cite{Decker:1993ut}. 
For the masses in Ref.~\cite{ParticleDataGroup:2026mpi},
one has $r^2=6.17\times10^{-3}$ and $7.72\times10^{-2}$, respectively, 
giving the maximum photon energies:
\begin{equation}
  \egstarmax=\frac{\Mt^2-m_P^2}{2\Mt}=
  \begin{cases}
     0.883\GeV, & P=\pi,\\
     0.820\GeV, & P=K.
   \end{cases}
\label{eq:endpoint}
\end{equation}

\subsection{The kernels used in \PHOTOS}
\label{sec:crude}

\PHOTOS\ does not sample the $\tau^- \to P^- \nu_\tau \gamma$ matrix element in one step.
First, it generates a trial photon from a crude distribution,
and then accepts it with the following weight~\cite{Barberio:1990ms,Barberio:1993qi,Golonka:2006tw,Nanava:2006vv}:
\begin{equation}
  \texttt{W}=\texttt{WT1}\cdot\texttt{WT2}\cdot\texttt{WT3}.
\label{eq:phocor}
\end{equation}
The trial photon is defined by its energy fraction $x$ from Eq.~\eqref{eq:xy},
the cosine $c_\theta$ of its angle to the charged meson $P$ in the $(P\nu)$ rest frame,
and the azimuthal angle $\phi$.
The $(P\nu)$ rest frame differs from the $\tau$ rest frame, as described in Sec.~\ref{sec:frame}.
The invariant mass squared of the $(P\nu)$ system after the emission is
\begin{equation}
  s_1=\Mt^2(1-x),
\label{eq:s1}
\end{equation}
because the photon is massless.
The crude density is
\begin{equation}
  \rho^{\rm crude}\propto\frac{A(\hat x)}{x}\,\frac{1}{1-\frac{\beta_0 }{1+r^2}c_\theta} ,
\label{eq:crude}
\end{equation}
where $\hat x=x/\beta_0$ with the kinematic maximum of $x$ given by $\beta_0=1-r^2$,
as in Eq.~\eqref{eq:bounds}. Here $A(\hat x)=\tfrac12\bigl[1+(1-\hat x)^2\bigr]$,
such that $A(\hat x)/x$ has the shape of the Altarelli--Parisi splitting function of a
spin-$\tfrac12$ emitter, and $\frac{\beta_0}{1+r^2}$ is the meson velocity in
the $\tau$ rest frame before the photon is emitted.

The three factors share the work in the implementation of the \PHOTOS\ correction~\cite{Golonka:2006tw,Nanava:2006vv},
and each factor has a single role: the de-presampler \texttt{WT1} undoes the crude density presampler,
\texttt{WT2} is the exact phase-space Jacobian including all mass effects,
and \texttt{WT3} is the squared matrix element.
Only \texttt{WT3} is the decay-channel-dependent factor and varies according to specific kernel choices.

With the factor names used in the \PHOTOS\ program routines~\cite{Nanava:2006vv}:
\begin{align}
  \texttt{WT1} &= \frac{x\left(1 - \frac{\beta_0}{1+r^2}\, c_\theta\right)}{A(\hat{x})},
  \qquad
  \texttt{WT2} = x\,\frac{\beta_1}{\beta_0},
  \label{eq:wt12} \\
  \texttt{WT3}^{\mathrm{scalar}} &= \frac{\beta_1^2 (1 - c_\theta^2)(1 - x)}{2x^2 D^2},
  \label{eq:wt3scalar}
\end{align}
where \texttt{WT3} corresponds to scalar parent decaying into two scalar daughters
with masses $m_1$ and $m_2$, and $D$ is given by:
\begin{equation*}
  D=1+\frac{m_1^2}{s_1}-\frac{m_2^2}{s_1}-\beta_1 c_\theta,
  \qquad
  \beta_1=\lambda^{1/2}\Bigl(1,\frac{m_1^2}{s_1},\frac{m_2^2}{s_1}\Bigr).
\end{equation*}
Here $\beta_1$ is twice the momentum of $m_1$, in units of $\sqrt{s_1}$, in the rest frame of the $(P\nu)$ system
after emission of the photon, and $\lambda$ is the K\"all\'en function~\cite{ParticleDataGroup:2026mpi}.

For $\tau^- \to P^- \nu_\tau \gamma$, we have $m_1=m_P$ and $m_2=0$, and
\begin{align}
    \beta_1 &= 1 - \frac{m_P^2}{s_1} = \frac{1 - x - r^2}{1 - x}, \label{eq:beta1} \\
    D       &= 1 + \frac{m_P^2}{s_1} - \beta_1 c_\theta . \label{eq:D}
\end{align}
With these definitions, it is straightforward to see that the \PHOTOS\ program is consistent
with the soft-photon theorem~\cite{Low:1958sn,Burnett:1967km} in the limit:
\begin{equation}
  \texttt{W}\;\xrightarrow[x\to0]{}\;
  \frac{(\frac{\beta_0}{(1+r^2)})^{2}(1-c_\theta^{2})}{2(1-(\frac{\beta_0}{(1+r^2)}) c_\theta)},
\label{eq:softweight}
\end{equation}
which provides a test of the normalization for the correction factors.

\section{Implementation}
\label{sec:impl}

Squaring Eq.~\eqref{eq:MIB}, summing over the spin states of the leptons and
polarization states of the photons, and normalizing to the Born-level width, we obtain
\begin{equation}
  \frac{\dd^2\Gamma_{\rm IB}}{\dd x\,\dd y}
  =\frac{\alpha}{2\pi}\,\fib(x,y,r^2)\,
   \frac{\Gamma_{\tau\to\nu P}}{(1-r^2)^2},
\label{eq:d2G}
\end{equation}
with the exact kernel to all orders in $r^2$
\begin{equation}
  \fib(x,y,r^2)=
  \frac{N_{\rm IB}(x,y,r^2)\,(r^2-y+1)}{(r^2-x-y+1)^2\,x^2},~\text{where}
\label{eq:fib}
\end{equation}
\begin{equation}
  N_{\rm IB}=r^4(x+2)-2r^2(x+y)+(x+y-1)(2-3x+x^2+xy).
\label{eq:Nib}
\end{equation}
Although the massless limit is not universally applicable, it is instructive to study it,
since the kernel then becomes
\begin{equation}
  \fib(x,y,0)=\frac{\bigl[\,1+(1-x)^2-x(1-y)\,\bigr](1-y)}{(x+y-1)\,x^2}.
\label{eq:fib0}
\end{equation}
Comparing this limit with that of the decay of a scalar parent shows
that the square bracket in Eq.~\eqref{eq:fib0} is replaced by $2(1-x)$.
The difference $x(x+y-1)$ comes from the combined effects of the spin-dependent term in Eq.~\eqref{eq:MIB},
and the Lorentz structure of the $V\!-\!A$ current.
It vanishes for photons collinear with the meson and grows with the photon energy.

To use the exact kernel $\fib(x,y)$ for our decay modes instead of Eq.~\eqref{eq:wt3scalar},
we must relate the generation variables $(x,c_\theta)$ to the invariants $(x,y)$ on which $\fib$ depends.
The phase-space parametrization of \PHOTOS\ is not changed.
We merely express $y$ as a function of its coordinates $y(x,c_\theta)$; this is a change of variables.
In the \PHOTOS\ literature~\cite{Barberio:1990ms,Barberio:1993qi,Nanava:2006vv,Golonka:2006tw},
a ``map'' usually denotes the phase-space parametrization itself, together with the density it induces;
here, ``map'' refers only to the change of variables $y(x,c_\theta)$.

This procedure takes three steps:
\begin{enumerate}
    \item identify the reference frame in which $c_\theta$ is defined (Sec.~\ref{sec:frame});
    \item derive the kinematic map $y(x,c_\theta)$ (Sec.~\ref{sec:map}); and
    \item compute the final event weight by dividing the exact density
      by the density used by the generator (Sec.~\ref{sec:wt3}).
\end{enumerate}

\subsection{The frame of the generated angle}
\label{sec:frame}

The angle $c_\theta$ defined in Sec.~\ref{sec:crude} is most easily understood in the simplest case
of a single-photon emission~\cite{Barberio:1993qi}, which proceeds in three steps:
\begin{enumerate}
\item The photon energy fraction $x$ fixes the invariant mass squared $s_1$ of the $(P\nu)$ system.
  In the $(P\nu)$ rest frame, the meson and neutrino are back-to-back, with their kinematics fixed entirely by $x$.
\item In this frame, the photon has energy $\tfrac12\Mt x/\sqrt{1-x}$,
  and the cosine of its angle to the charged meson, $c_\theta$,
  is chosen in the $[-1,1]$ range, with a peak at the collinear configuration.
\item Finally, all particle momenta are boosted along the photon axis to the $\tau$ rest frame.
\end{enumerate}

This construction is fundamental to \PHOTOS\ because it decomposes a point in the $n$-body phase space
from its four-momenta back into a set of parametrization variables,
which are then supplemented with additional ones to define the full $(n+1)$-body phase space parametrization.
By defining these extra photon variables in the carefully chosen $(P\nu)$ rest frame,
hereafter the reduced rest frame,
the algorithm ensures that all kinematic boundaries are strictly respected
and the associated phase-space Jacobians can be calculated exactly.
\PHOTOS\ builds its multiple-photon predictions by iterating the same procedure and thereby enforcing energy--momentum
conservation for each successive photon emission~\cite{Golonka:2005pn,Golonka:2006tw,Nanava:2006vv}.
Any change therefore propagates into the multiplicity distribution and
the correlations between the radiated photons.

\subsection{The linear map \texorpdfstring{\boldmath$y(x,c_\theta)$}{y(x, cθ)}}
\label{sec:map}

In the following, we use the variables $(x,y)$ under slightly different names,
without modifying the core parametrization of \PHOTOS.
In the reduced frame, two-body kinematics fixes the meson energy $E_P^R$ and
the magnitude of its momentum $|\vec p_P^{\,R}|$ completely at a given $x$,
the neutrino being massless, as follows:
\begin{equation}
  E_P^R=\frac{\Mt(1-x+r^2)}{2\sqrt{1-x}},\qquad
  |\vec p_P^{\,R}|=\frac{\Mt(1-x-r^2)}{2\sqrt{1-x}},
\label{eq:redkin}
\end{equation}
so that the only remaining variable is $c_\theta$, which is distributed according to Eq.~\eqref{eq:wt12}.
The $\tau^-$ rest frame is obtained by a boost $B$ along the photon axis, opposite to the photon direction,
since the $P\nu$ system recoils against the photon.
With Lorentz factor $\gamma_B = \frac{1-x/2}{\sqrt{1-x}}$, the meson energy is:
\begin{align}
  E_P &= \gamma_B\bigl(E_P^R - \beta_B\,|\vec p_P^{\,R}|\,c_\theta\bigr), \label{eq:EPboost}
\end{align}
where $\beta_B = \sqrt{1-\frac{1}{\gamma_B^2}}$.
Using $y=2E_P/\Mt$ then gives a map that is linear in $c_\theta$ and
single-valued,
\begin{equation}
  y(x,c_\theta)=\frac{(2-x)(1-x+r^2)-x(1-x-r^2)\,c_\theta}{2(1-x)},
\label{eq:map}
\end{equation}
with Jacobian
\begin{equation}
  \Bigl|\frac{\dd y}{\dd c_\theta}\Bigr|=\frac{x(1-x-r^2)}{2(1-x)}
  =\frac{x\,\beta_1}{2} =\frac{\beta_0}{2}\,\texttt{WT2}.
\label{eq:jac}
\end{equation}

At $c_\theta=+1$ the map returns $y=1-x+r^2/(1-x)$,
and at $c_\theta=-1$ it returns $y=1+r^2$. These are exactly
the phase-space boundaries of Eq.~\eqref{eq:bounds}, for every $x$.
Since the map is linear in $c_\theta$ with a non-vanishing slope for $0<x<1-r^2$, and its
denominator $2(1-x)\ge 2r^2>0$ never vanishes, it is a bijection of
$c_\theta\in[-1,1]$ onto the full physical range of $y$.
Hence every generated $c_\theta$ corresponds to a physical configuration,
and no phase-space veto is needed.
This makes the \PHOTOS\ correction implementable as a single-step reweighting procedure.

\subsection{The replacement and normalization}
\label{sec:wt3}

To reproduce the double-differential decay rate of Eq.~\eqref{eq:d2G},
the expected target density $\rho^{\rm ex}$ is given by:
\begin{equation}
    \rho^{\rm ex}\propto\fib\bigl(x,y(x,c_\theta),r^2\bigr)\,\Bigl|\frac{\dd y}{\dd c_\theta}\Bigr|.
\end{equation}
Since $\rho^{\rm crude}$ multiplies all three weights,
we derive the following expression for the matrix-element correction
\begin{equation}
  \texttt{WT3}
  =\frac{1}{N}\,
   \frac{\rho^{\rm ex}}{\rho^{\rm crude}\,\texttt{WT1}\,\texttt{WT2}}
  =\frac{\fib\,\beta_0}{2N},
\label{eq:wt3raw}
\end{equation}
where $N$ is a constant.
The constant $N$ is fixed by requiring that the soft limit of the total weight remain as given in Eq.~\eqref{eq:softweight}.
To leading order in $x$ at fixed $r^2$, Eqs.~\eqref{eq:fib} and~\eqref{eq:map} give
\begin{equation}
  \rho^{\rm ex}
  \;\xrightarrow[x\to0]{}\;
  \frac{(1-r^2)^2}{x}\,
  \frac{(\frac{\beta_0}{1+r^2})^2(1-c_\theta^2)}{(1-(\frac{\beta_0}{1+r^2}) c_\theta)^2}.
\label{eq:softdip}
\end{equation}
which is the soft limit of the target density.
Here, the $1/x$ describes the infrared behavior of the photon spectrum, as in the crude density of Eq.~\eqref{eq:crude}.

Thus, the limit of the final weight $\texttt{W}=\frac{\rho^{\rm ex}}{N\rho^{\rm crude}}$ is
\begin{equation}
  W \;\xrightarrow[x\to0]{}\;
  \frac{(1-r^2)^2}{N}\,
  \frac{(\frac{\beta_0}{1+r^2})^2(1-c_\theta^2)}{1-(\frac{\beta_0}{1+r^2}) c_\theta}.
\end{equation}
Comparing this with Eq.~\eqref{eq:softweight}, we get $N=2(1-r^2)^2$.
Hence,
\begin{equation}
  \texttt{WT3}
  =\frac{\fib\bigl(x,\,y(x,c_\theta),\,r^2\bigr)}{4\,(1-r^2)},
\label{eq:wt3new}
\end{equation}
with $y(x,c_\theta)$ from Eq.~\eqref{eq:map}, is the required replacement for $\tau^-\!\to P^-\nu_\tau$ decays.
This ensures that the soft limit remains unchanged, while extending the correction to the high-energy regime.

The new kernel is selected by a run-time switch \texttt{IB\_ME\_FD}.
For $\texttt{IB\_ME\_FD}=1$, \texttt{WT1} and \texttt{WT2} are untouched as in Eq.~\eqref{eq:wt12},
while \texttt{WT3} is replaced by the expression in Eq.~\eqref{eq:wt3new}.
When $\texttt{IB\_ME\_FD}=0$, the \PHOTOS\ correction is left unchanged as in the original algorithm~\cite{Barberio:1993qi}.

\section{Tests and results}
\label{sec:tests}

We generated $1.0\times10^8$ $e^+e^- \to \tau^+\tau^-$ events using the \texttt{KK2F} Monte Carlo,
with both $\tau$ leptons decaying into a charged pseudoscalar meson ($P = \pi,K$) and a neutrino via \TAUOLA.
We implemented the full matrix element for the inner-bremsstrahlung (IB) process from Eq.~\eqref{eq:MIB}
for the $\tau^- \to P^- \nu_\tau \gamma$ decays, while for the $\tau^+ \to P^+ \bar{\nu}_\tau$ decays
we use only the Born-level process and applied the radiative corrections using \PHOTOS.

\subsection{Observables and the multiphoton algorithm}

The non-Markovian algorithm of \PHOTOS\ is based on a complete, exact phase-space parametrization
and on universal, process-independent, eikonal parts of matrix elements, both for real and virtual photons.
This leads to a crude-level Poisson distribution for the number of photons,
and matrix-element-based corrections are implemented.

Following Refs.~\cite{Golonka:2005pn,Nanava:2006vv}, we use two observables for these tests.
The first is the photon energy in the rest frame of the $\tau$ lepton,
which is sensitive to the collinear and non-infrared components.
The second is the invariant mass $m_{P\gamma}$,
whose upper end selects hard photons emitted at large opening angle to the meson.

\begin{figure*}[tb]
\begin{minipage}[t]{0.48\textwidth}
\includegraphics[width=\linewidth,page=1]{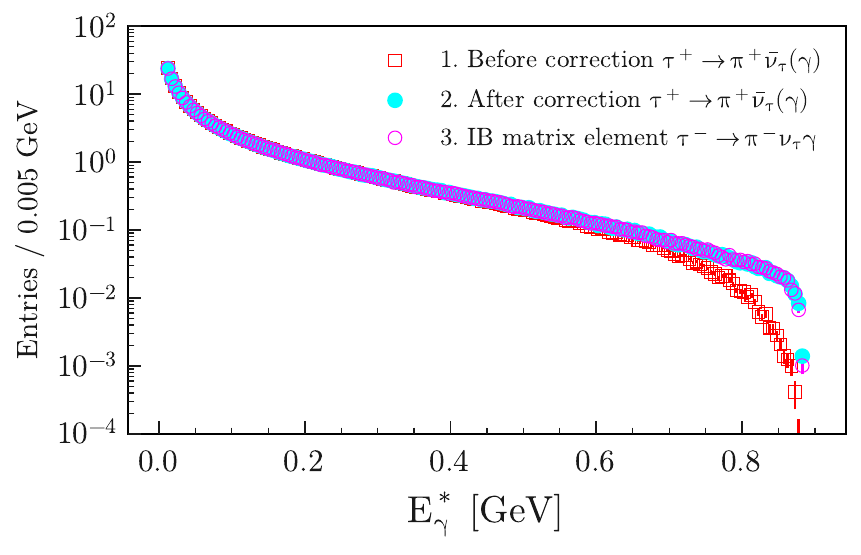}%
\caption{\label{fig:after}%
Photon energy in the $\tau$ rest frame for $P = \pi$: 
the full matrix element in magenta open circles,
Born-level with \PHOTOS\ correction in the old implementation in red open squares,
and in the new implementation in cyan filled circles.
All distributions are normalized to unit area.}
\end{minipage}\hfill
\begin{minipage}[t]{0.48\textwidth}
\includegraphics[width=\linewidth]{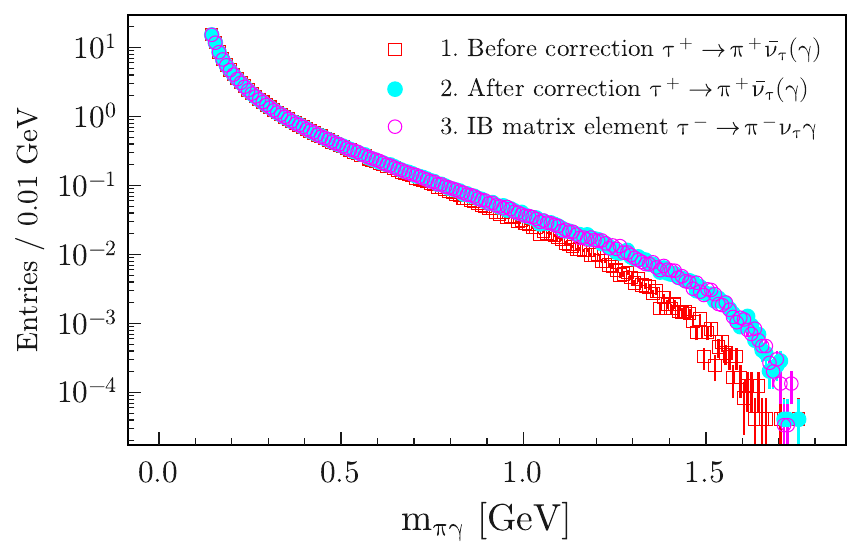}%
\caption{\label{fig:afterm}%
The pion--photon invariant mass: the full matrix element in magenta open circles,
Born-level with \PHOTOS\ correction in the old implementation in red open squares,
and in the new implementation in cyan filled circles.
All distributions are normalized to unit area.}
\end{minipage}
\end{figure*}

\begin{figure*}[tb]
\begin{minipage}[t]{0.48\textwidth}
\includegraphics[width=\linewidth,page=1]{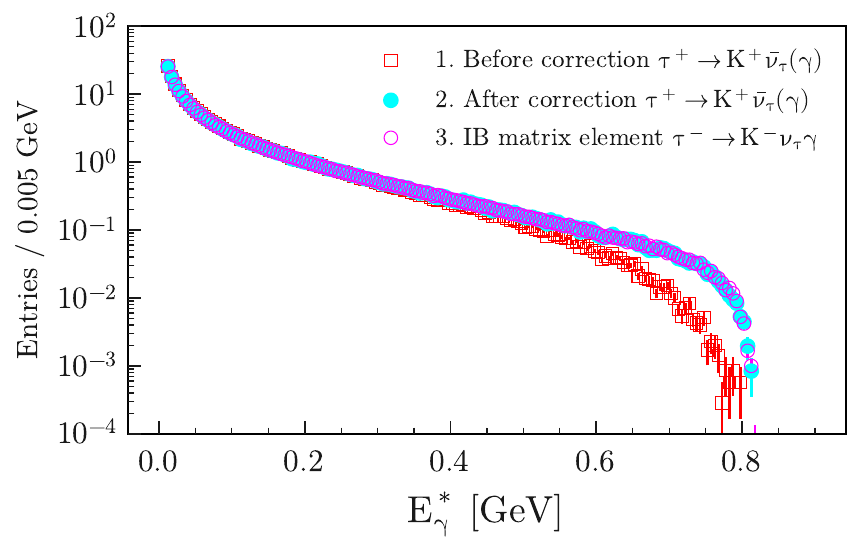}%
\caption{\label{fig:Kafter}%
Photon energy in the $\tau$ rest frame for $P = K$: 
the full matrix element in magenta open circles,
Born-level with \PHOTOS\ correction in the old implementation in red open circles,
and in the new implementation in cyan filled circles.
All distributions are normalized to unit area.}
\end{minipage}\hfill
\begin{minipage}[t]{0.48\textwidth}
\includegraphics[width=\linewidth]{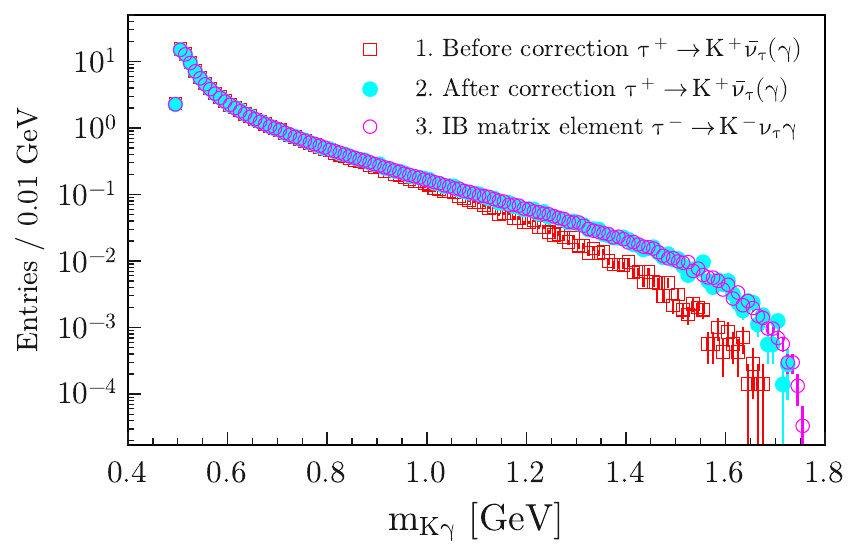}%
\caption{\label{fig:Kafterm}%
The kaon--photon invariant mass: the full matrix element in magenta open circles,
Born-level with \PHOTOS\ correction in the old implementation in red open squares,
and in the new implementation in cyan filled circles.
All distributions are normalized to unit area.}
\end{minipage}
\end{figure*}

Figs.~\ref{fig:after} and~\ref{fig:afterm} show these distributions for the $P = \pi$ mode,
whereas Figs.~\ref{fig:Kafter} and~\ref{fig:Kafterm} are for the $P = K$ mode.
A minimum photon-energy threshold must be applied consistently in benchmark comparisons.
Photons from both $\tau$ leptons are required to have $\egstar>0.01\GeV$
so that all distributions can be normalized to unit area for ease of comparison.

\subsection{Differences in the high-energy region}

Predictions with the default process-independent kernel in \PHOTOS, shown by the red curves,
coincide with the full IB matrix-element calculation for $\egstar\lesssim0.5\GeV$ and diverge above this value.
At the endpoint, the full IB matrix element exceeds the old \PHOTOS\ prediction by several orders of magnitude.
The invariant-mass distributions show a similar pattern: at the upper end,
the full IB matrix element lies above the old \PHOTOS\ prediction all the way up to $\Mt$.

Agreement in the soft region is expected because the soft terms are
fixed by the soft-photon theorem~\cite{Low:1958sn,Burnett:1967km}
and the collinear logarithms are universal.
This agreement confirms that the two calculations share the same soft pole and eikonal structure.
The deficit in the high-energy regime comes from the spin term $x(x+y-1)$ of Sec.~\ref{sec:fib}.
Such a shortfall was already noted in the original study by Decker and Finkemeier~\cite{Decker:1994kw};
the present analysis traces the deficit to the universal, decay-channel-independent kernel used in \PHOTOS.
In this region of phase space, the assumptions behind the scalar QED model may not hold,
and data-driven structure-dependent form factors may be necessary in the future.

The prediction with the new decay-specific kernel in \PHOTOS\ using Eq.~\eqref{eq:wt3new}
follows the full IB matrix-element calculation across the whole photon spectrum.
The kaon mode is treated with the same \PHOTOS\ correction, without further modification.

\subsection{Photon multiplicity in multi-emission modes}
\label{sec:nphot}

The \PHOTOS\ bremsstrahlung generation can be performed in three configurations:
\begin{enumerate}
\item the radiation is generated up to single-photon emission,
  which is useful for tests against matrix element calculations;
\item up to double-photon generation, which is useful for comparisons with second-order matrix element calculations
  and to verify whether the iterative mechanism of matrix element construction works optimally; and
\item the exponentiated mode, which is the most complete implementation of the \PHOTOS\ corrections,
  generating multiphoton configurations over the whole phase space.
\end{enumerate}

Tables~\ref{tab:nphot} and~\ref{tab:nphotK} tabulate the average photon multiplicity for pion and kaon modes,
respectively, before and after the replacement of the kernel.
Since the modification mainly affects the hard region and the soft limit is unchanged by construction,
the multiplicities increase slightly after the correction, as expected.
They also increase from the single-photon to the double-photon and exponentiated modes.
The effect of the correction can be obtained from the ratio of photon multiplicities
for the exponentiated case between after and before the correction. The corrections of $0.3\%$ and $0.5\%$
are thus quoted as systematic uncertainties for the pion and kaon modes, respectively.

\begin{table*}[tb]
\caption{\label{tab:nphot}%
Average photon multiplicity for $\tau^\pm\!\to\pi^\pm\nu_\tau(\gamma)$ with \PHOTOS, before and after the
kernel replacement Eq.~\eqref{eq:wt3new}, in the three configurations of
\PHOTOS. Photons are counted with $\egstar>0.01\GeV$ in the $\tau$ rest frame.
The uncertainty on the average is of order $\sim10^{-5}$ for the sample of $10^8$ events.}
\begin{ruledtabular}
\begin{tabular}{lccc}
Configuration & Before & After & Ratio\\
\hline
Single-photon        & $0.0242$ & $0.0244$  &  1.008\\
Double-photon      & $0.0418$ & $0.0421$ & 1.007\\
Exponentiated        & $0.1092$ & $0.1095$ & 1.003\\
\end{tabular}
\end{ruledtabular}
\vspace{2ex}
\caption{\label{tab:nphotK}%
As Table~\ref{tab:nphot}, for $\tau^\pm\!\to K^\pm\nu_\tau(\gamma)$.}
\begin{ruledtabular}
\begin{tabular}{lccc}
Configuration & Before & After & Ratio\\
\hline
Single-photon        & $0.0070$ & $0.0072$  & 1.028\\
Double-photon      & $0.0125$ & $0.0127$ & 1.016\\
Exponentiated        & $0.0337$ & $0.0339$ & 1.005\\
\end{tabular}
\end{ruledtabular}
\end{table*}

\section{Summary}
\label{sec:summary}

We have installed the exact scalar QED $\mathcal{O}(\alpha)$ inner-bremsstrahlung
kernel for $\tau^\pm\!\to P^\pm\nu_\tau\gamma$, $P=\pi,K$, into
\PHOTOS. The kernel itself is standard QED for a point-like charged
scalar and is taken from Refs.~\cite{Decker:1993ut,Arroyo-Urena:2021nil};
the work reported here is its expression in the generation variables of the
algorithm and the demonstration that it can be installed efficiently and accurately.
For both the pion and the kaon, the corrected \PHOTOS\ reproduces the exact photon-energy and $m_{P\gamma}$ spectra
up to the kinematic endpoint, leaving the soft region untouched. The photon multiplicities in the single-photon,
double-photon and exponentiated modes are unchanged at the per-mille level,
but are now exact within the domain of validity of scalar QED.

\begin{acknowledgments}
  This work was supported by the U.S. Department of Energy under Research Award No.~DE-SC0022350,
  and by the Polish National Science Centre under grant
  No.~2023/\allowbreak 50/\allowbreak A/\allowbreak ST2/\allowbreak 00224.
\end{acknowledgments}

\bibliography{photos_pigamma}

\end{document}